# Robust Lifshitz-Reconstructed Quantum Hall States in Bernal-Stacked Tetralayer Graphene

Zhengyu Su[1,2,#], Lipeng Hou[1,3,#], Wanyu Qian[1,2,#], Linshang Chen[1,2], Kenji Watanabe[4,5], Takashi Taniguchi[4,5], Wen-Kai Lou[1,2], Zhongming Wei[1,2,*], Ping-Heng Tan[1,2,*] and Yanmeng Shi[1,2,*]

[1]*State Key Laboratory of Semiconductor Physics and Chip Technologies, Institute of Semiconductors, Chinese Academy of Sciences, Beijing 100083, China*

[2]*Center of Materials Science and Optoelectronics Engineering, University of Chinese Academy of Sciences, Beijing 100049, China*

[3]*School of Advanced Interdisciplinary Sciences, University of Chinese Academy of Sciences, Beijing 100049, China*

[4]*Research Center for Electronic and Optical Materials, National Institute for Materials Science, 1-1 Namiki, Tsukuba 305-0044, Japan*

[5]*Research Center for Materials Nanoarchitectonics, National Institute for Materials Science, 1-1 Namiki, Tsukuba 305-0044, Japan*

[#]These authors contributed equally to this work

*E-mail: zmwei@semi.ac.cn, phtan@semi.ac.cn, ymshi@semi.ac.cn

## Abstract

**Quantum Hall states are traditionally governed by internal degrees of freedom such as spin and valley, while the role of momentum-space Fermi-surface topology in determining Landau-level hierarchy remains largely unexplored. Here, we investigate Bernal-stacked tetralayer graphene, where trigonal warping reconstructs the low-energy electronic structure into multiple symmetry-related Fermi pockets, providing a unique platform to explore the role of Fermi surface topology in the quantum Hall regime. We observe exceptionally robust sixfold quantum Hall states that emerge under finite displacement fields and remain fully quantized down to magnetic fields as low as 35 mT, substantially below the field scale at which neighboring quantum Hall states disappear. Combined experimental and theoretical analysis indicates that these states originate from Landau quantization of a trigonal-warping-induced three-pocket Fermi surface, resulting in a sixfold Landau level degeneracy arising from spin and pocket degrees of freedom. At higher magnetic fields, interaction-driven quantum Hall ferromagnetic states further reveal the multicomponent nature of the Landau-level spectrum. Our results establish a distinct class of Lifshitz-reconstructed quantum Hall states, where emergent momentum-space degrees of freedom arising from Fermi-surface topology directly shape Landau-level hierarchy and quantum Hall robustness.**

# Main Text

## Introduction

Multilayer graphene systems with competing symmetries have been exceptional testbeds to study the strong electronic correlations induced by twisting[1–11], rhombohedral stacking[12–18] or proximitized spin-orbit coupling[19–22]. In the absence of magnetic field, these systems host a wide variety of interaction-driven phases, including unconventional superconductivity, correlated insulators, and integer and fractional Chern states. In the quantum Hall regime, the spin and valley degrees of freedom in graphene give rise to approximately SU(4)-symmetric Landau levels. When partially filled, exchange interactions lift these degeneracies and stabilize a variety of quantum Hall isospin ferromagnetic states with spontaneous spin and/or valley order[23–27]. While most quantum Hall phenomena in graphene are understood in terms of internal quantum numbers such as spin and valley, the role of momentum-space Fermi-surface topology in determining Landau-level hierarchy remains much less explored. Bernal-stacked tetralayer graphene (B4LG) represents a particularly rich system in this regard[28–30]. Previous works have shown that B4LG hosts two hybridized bilayer graphene (BLG)-like quadratic bands with heavy (M-band) and light (m-band) effective masses, and the trigonal warping persists to relatively large energies $\approx 10$ meV, producing strong trigonal warping and Lifshitz reconstruction of the low-energy Fermi surface into multiple symmetry-related pockets[15,28]. Unlike conventional internal degrees of freedom, this pocket degree of freedom emerges from the geometry and symmetry of momentum space and can directly participate in Landau quantization. These emergent pockets provide an additional momentum-space degree of freedom beyond conventional spin and valley degeneracies[15,31].

Here we demonstrate that Landau quantization of a trigonal-warping-induced three-pocket Fermi surface gives rise to exceptionally robust sixfold degenerate quantum Hall states in Bernal tetralayer graphene. In particular, the states with filling factor $\nu = \pm 6$ remain fully quantized down to magnetic fields as low as 35 mT and arise from a sixfold degeneracy originating from spin and pocket degrees of freedom, rather than the conventional fourfold spin and valley symmetries. In addition to the single-particle features, we observed a series of interaction-induced symmetry-broken QH states in B4LG. In quantizing magnetic fields, multicomponent symmetry-broken quantum Hall ferromagnetic states arise resulting from the competing multi-degrees of freedom. The lifted orbital, spin and valley degeneracies lead to a rich LL crossing pattern. Our results establish a distinct class of Lifshitz-reconstructed quantum Hall states in which the quantum Hall hierarchy directly encodes the geometry and symmetry of a reconstructed Fermi surface.

## Results

### Multiband electronic structure and Fermiology

Supplementary Fig. S1a displays the lattice structure of B4LG with hopping parameters. Each unit cell contains eight carbon atoms: four non-dimer sites ($A_1$, $B_2$, $A_3$, $B_4$) and four dimer sites ($B_1$, $A_2$, $B_3$, $A_4$), where $A_i/B_i$ indicate A/B sublattices on the *i*th layer. Fig. 1a shows the schematic of the device where B4LG is encapsulated between two hexagonal boron nitride (hBN) flakes. The device is fabricated using the standard cut-and-pick method, and graphite top and bottom gates are used to reduce the potential fluctuations. With dual-gate configuration, we are able to tune carrier density $n$ and vertical displacement field $D$ independently. The details of the fabrication and electrical measurement can be found in Supplementary Materials (SM).

Fig. 1b plots the calculated three-dimensional band structures of B4LG when the potential energy difference $U = 0$ and $U = 83$ meV between the topmost and bottommost layer, respectively, using the tight-binding model. The band structure of B4LG consists of two BLG-like bands with distinct effective masses. We use the same hopping parameters as previous works[29,32]. In particular, isolated three-pocket Fermi surfaces emerge in low energy (Fig. 1b), revealing a Lifshitz reconstruction of the low-energy Fermi surface into disconnected electron and hole pockets induced by trigonal warping. Fig. 1c displays the four-terminal resistance as a function of carrier density and displacement field $R_{xx}$ $(n, D)$ at $B = 0$, that exhibits typical transport properties of B4LG. The intricate multiple resistance peaks that depend on $n$ and $D$ are due to the highly tunable Lifshitz transitions. $R_{xx}(n, D)$ at $B = 1$ T is shown in Supplementary Fig. S1b, and the two sets of LLs from two BLG-like bands lead to a rich LL-crossing pattern.

To further understand its band structure, we investigate the fermiology of B4LG, based on the results of Shubnikov-de Haas oscillations at $D = 0$ and low magnetic fields to study the interplay between the two parabolic bands. The raw data are shown in Supplementary Fig. S2. The oscillation periods $f_B$ are extracted through numerical fast Fourier transform (FFT) of $R_{xx}$ $(1/B)$. The lower bound of the magnetic field range used for the FFT analysis is chosen by the lowest $B$ where oscillations start emerging, which is $\approx 0.7$ T in our data. The upper bound is chosen before the emergence of $B$ induced phase transitions, which is $\approx 3.5$ T in our data. The oscillation frequency is normalized by the total carrier density $f_v = f_B \times e/nh$, where $e$ is the elementary electron charge, $h$ is the Planck’s constant, and $f_v$ represents the fraction of the total Fermi surface size enclosed by a given closed cyclotron orbit. On the electron side, we observe two fundamental frequencies, $f_e^1$ and $f_e^2$, indicated by black arrows. These two fundamental frequencies correspond to the Fermi surfaces of the M- and m-bands, respectively, and the sum of these two frequencies is constant $f_e^1 + f_e^2 = 0.25$, due to the fourfold degeneracy. The m-band’s Fermi surface starts to emerge at carrier density $n \approx 1.45 \times 10^{12}$ $cm^{-2}$. Interestingly, two additional frequencies simultaneously emerge. One is the sum of these two frequencies at a constant of $f_v = 0.25$. The other is the difference of the two fundamental frequencies $f_e^1 - f_e^2$, marked by red arrows. A closer examination reveals that the appearance of the additional frequencies depends on magnetic fields. For instance, shown in Supplementary Fig. S2d, when we compute FFT over a range of (0.7 T, 1.5 T), only the two fundamental frequencies appear, and the additional frequencies emerge in the FFT analysis over a range of (0.7 T, 3.5 T). The observation of the sum and difference of the fundamental frequencies is very similar to that in magnetic breakdown, where electrons can tunnel between two adjacent Fermi surfaces under strong magnetic fields[33–35]. The observation of sum and difference frequencies provides evidence for magnetic-breakdown-induced coherent tunneling between the two BLG-like bands. We also made similar observations on the hole side, where two fundamental frequencies $f_h^1$ and $f_h^2$ correspond to the Fermi surfaces of two parabolic bands. Although we cannot completely rule out that these sum and difference frequencies result from non-linear intermixing[36], their magnetic field dependence suggests that $B$-induced tunneling may occur between two BLG-like bands in B4LG, calling for further investigations.

## Quantum Hall and symmetry-broken states

We next examine the transport properties in quantizing magnetic fields. Fig. 2a shows $\sigma_{xx}(n, B)$ at $D = 0$. There are two sets of LLs dispersing in $B$ with different slopes, arising from two BLG-like bands and leading to a rich pattern of LL crossings. Below $B = 3.5$ T, both spin and valley degeneracies are preserved and the filling factors of single-particle QH states at $v = \pm12, \pm16, \pm20, \ldots$ jump by 4. The QH state at $v = 0$ is fully developed at $B > 3$ T, implying the high quality of our device. The quantum oscillation at CNP as a function of $B$ also appears due to the LL crossings [37], shown in Supplementary Fig. S3. To account for the intricate QH states, we calculate the LL spectra at zero interlayer potential $U = 0$, shown in Fig. 2b. Clearly, two sets of LLs converge to different origins. Each LL can be characterized by the sub-band (M for heavy-mass and m for light-mass sub-band), LL index n, and + (-) for electron- (hole-) like bands. The zeroth LLs in two BLG sub-bands are labeled as (M/m,0) and (M/m, -1). These orbital degeneracies in zeroth-LLs are preserved at low magnetic field and lifted in high magnetic fields. The low-field single-particle QH states can be well understood by our non-interacting calculations.

In higher magnetic fields when $B > 3.5$ T, symmetry-broken states start to appear. In high-energy LLs, the fourfold degeneracy is lifted by $B$, and those doubly degenerate QH states at $v = \pm14, \pm18, \pm22, \ldots$ emerge. Between the adjacent m-band LLs, it is the LLs from pure heavy-mass BLG-like parabolic sub-band, and the wavefunctions of high-energy LLs in a single valley are equally spread among real space sublattices. Fig. 2a is taken under $D = 0$, and the valley degeneracy should be preserved. Therefore, we attribute these doubly degenerate QH states with $|v| > 12$ as spin polarized and valley coherent, as proposed previously[25].

More striking are those states with filling factors $|v| < 12$, where the lowest LLs of both sub-bands, i.e., (M, 0) and (M, -1) from M-band, and (m, 0) and (m, -1) from m-band, are completely symmetry-broken. These symmetry-broken states give rise to the non-degenerate QH states with filling factors from $v = \pm1$ to $v = \pm11$, and the crossings between the parabolic bands make the Landau fan even more complex. These interaction-driven states further demonstrate the multicomponent nature of the Landau-level spectrum in B4LG.

On the hole side, the LLs of (M, 0) and (M, -1) cross with a series of LLs from m-band, and the highest cross point occurs with LL of (m, 1-) at $(n, B) = (0.9 \times 10^{12}\ \text{cm}^{-2}, 3.1\ \text{T})$. Below this crossing point, the QH state $v = -4$ is due to the filling of four-fold LL (m, 1-). Across this crossing point, this $v = -4$ transits to $v = -8$ by filling fourfold (M, 0) and (M, -1) LLs that are orbital degenerate. Above this crossing point, eightfold degeneracy of LLs (M, 0) and (M, -1) are lifted, giving rise to non-degenerate QH states from $v = -1$ to $v = -7$.

On the electron side, the lowest LLs of m-band (m, 0) and (m, -1) cross with a series of LLs from M-band, giving rise to the vertical crossing pattern at $n = 0.5 \times 10^{12}\ \text{cm}^{-2}$, and the topmost cross point is near $B \approx 6$ T. Similarly, below this crossing point, the QH state $v = 4$ is due to the filling of the fourfold LL (M, 1+). Above this crossing point, the energies of (m, 0) and (m, -1) are lower, and the symmetry-broken states from $v = 1$ to 7 appear. Notably, between the topmost crossing point at $B \approx 6$ T and the second topmost crossing point at $B \approx 3.5$ T, the symmetry-broken states at $v = 5$ to 11 already emerge due to the lifting of spin-valley degeneracy of LLs (m, 0) and (m, -1). In other words, these symmetry-broken LLs here with $v = 5$ to 12 are the same symmetry-broken LLs associated with $v = 1$ to 8 when $B > 6$ T. Fig. 2c-d plot $R_{xx}$ $(v, D)$ under $B = 4.8$ and 9 T, respectively. At $B = 4.8$ T, the state $v = 4$ is due to the filling of the fourfold LL (M, 1+), and the states at $v = 5$ to 12 are the symmetry-broken states of LLs (m, 0) and (m, -1). On the contrary, at $B = 9$ T, the states at $v = 1$ to 8 are the symmetry-broken states of LLs (m, 0) and (m, -1), and the state at $v = 12$ due to the filling of the fourfold LL (M, 1+). The symmetry-broken states and the LL crossings are summarized in Fig. 2e.

## Ultralow-field quantum Hall states from reconstructed Fermi pockets

Most remarkably, a qualitatively different quantum Hall regime emerges once a finite displacement field is applied. Fig. 3a shows the low-field magnetotransport data $R_{xx}(n, B)$ measured at zero displacement field, where spin-valley degeneracy leads to quantum Hall states with filling factors separated by $\Delta\nu = 4$. The upper panel displays the experimental data, while the lower panel shows the calculated Gaussian-broadened density of states (DOS) as a function of magnetic field. The overall agreement between experiment and theory indicates that these quantum Hall states can be understood within a single-particle framework. The quantum Hall states at $\nu = 12, 24$ are resolved prior to that at $\nu = 8$, consistent with previous work[28]. This observation is the manifestation of trigonal warping under $D = 0$. The low-field quantum Hall spectrum at zero displacement fields exhibits conventional behavior: the quantum Hall states weaken rapidly with decreasing magnetic field and disappear below approximately 0.3 T.

In striking contrast, shown in Fig. 3b, at larger displacement fields ($D = 0.4$ V/nm), the Lifshitz-reconstructed three-pocket Fermi surface gives rise to exceptionally robust $\nu = \pm 6, \pm 18$ sequence which remains clearly visible down to much lower magnetic field. The experimental observations are reproduced by single-particle calculations of the DOS($n, B$), shown in the lower panels of Fig. 3b. The calculations demonstrate that the robust quantum Hall states emerge only in the strongly trigonal-warped regime. Although $\nu = 12$ and $\nu = 18$ states are also visible, $\nu = 6$ exhibits by far the strongest stability. This reflects the unusual Landau-level hierarchy generated by the reconstructed Fermi surface, where the lowest pocket-derived Landau-level manifold is energetically isolated from neighboring levels, producing a large gap. Such isolation is clearly visible in the calculated Landau-level spectra, shown in Supplementary Fig. S4.

Fig. 3c focuses on the even lower-field region, where the $\nu = \pm 6$ states extrapolate continuously to the origin and remain resolved over an exceptionally broad range of magnetic fields at $D = 0.4$ V/nm. As plotted in Fig. 3d, simultaneous measurements of longitudinal and Hall resistances reveal the formation of well-developed quantum Hall plateaus at $R_{xy} = h/6e^2$, accompanied by a vanishing longitudinal resistance, and the plateau persists down to as low as $B \approx 35$ mT. The persistence of the $\nu = \pm 6$ states to such low magnetic fields is remarkable. This mechanism differs fundamentally from conventional graphene quantum Hall states, where robustness is primarily associated with internal spin-valley degeneracy. Moreover, we perform the FFT analysis of $R_{xx}(n, B)$ at $D = 0.4$ V/nm, shown in Fig. S4e, f. We clearly observe the states of $f_v = 1/6$ and $1/12$.

In order to understand the characteristics of the robust QH states $\nu = \pm 6$, we investigate their evolution as a function of displacement field. Fig. 4a-b display the longitudinal resistance $R_{xx}(n, D)$ and Hall resistance $R_{xy}(n, D)$ measured at $B = 100$ mT. Black dashed lines correspond to fully developed quantum Hall states at $\nu = \pm 6$ in Fig. 4a. Remarkably, the $\nu = \pm 6$ states emerge only above a critical displacement field of approximately 0.15 V/nm, coincident with the displacement-field-induced valley splitting of the Landau levels. At low $D$, ripple-like crossing patterns emerge, indicative of Landau Level crossings and reconstructions. By comparing the Landau Level crossing points in the $R_{xx}(n, D)$ plane with single-particle simulations, we estimate that the externally applied $D$ is screened by a factor of approximately 4.8. Assuming a linear response, this yields an effective dielectric constant of $\varepsilon \approx 4.8$ for B4LG.

The calculated density of states, shown in Fig. 4c, reproduces the emergence of the $\nu = \pm 6, \pm 18, \pm 30 \ldots$ states at $B = 100$ mT and identifies their origin. In the large-displacement-field regime, the low-energy Fermi surface reconstructs into three symmetry-related pockets within a single valley. Because the displacement field lifts the valley degeneracy, the remaining degeneracy originates from the combination of spin degeneracy and the threefold pocket multiplicity, resulting in a total degeneracy of six. We also note that the low-$D$ ripple-like feature is also well captured by the calculations in Fig. 4c, which is possible due to the closely spaced LLs within the nominal $\nu = \pm 6, \pm 18$ gaps.

To quantify the robustness of the $\nu = 6$ state, we extract its energy gap from thermal-activation transport measurements at $B = 150$ mT. Fig. 4d compares the experimentally extracted gaps with the single-particle calculations. The activation gaps extracted from temperature-dependent measurements (black symbols) agree closely with those calculated directly from the single-particle Landau Level spectrum (red line), confirming that the Landau level gap can be effectively tuned by the displacement fields. The gap increases approximately sub-linearly with displacement field and reaches approximately 2 meV at $D = 0.45$ V/nm, in good agreement with theoretical predictions. The persistence of this gap to such low magnetic fields explains the remarkable stability of the $\nu = \pm 6$ states. The blue line in Fig. 4d displays $R_{xy}(D)$ at $B = 150$ mT and $n = 2.6 \times 10^{10}$ $cm^{-2}$, where well-developed quantum Hall plateaus are observed, reinforcing the robustness of single-particle quantization under moderate displacement fields. Although the experimentally observed $\nu = \pm 6$ states are well described within a single-particle framework, the unusual Lifshitz-reconstructed electronic structure may provide opportunities for interaction-driven topological phases. As an illustrative example, our mean-field calculations suggest that an interaction-induced symmetry-breaking state with Chern number $C = 6$ can be stabilized in an appropriate parameter regime (see Supplementary Material), motivating further systematic investigations[38,39].

Our results demonstrate a series of Lifshitz-reconstructed quantum Hall states arising from Landau quantization of a trigonal-warping-induced three-pocket Fermi surface that remain fully quantized to remarkably low magnetic fields. In contrast to conventional graphene quantum Hall states, whose degeneracies are determined by fourfold spin and valley symmetries, these states inherit their degeneracy directly from the geometry and symmetry of the reconstructed Fermi surface. The displacement field acts not simply as a symmetry-breaking parameter, but also a control knob that continuously tunes the Fermi-surface topology and the resulting Landau-level hierarchy.

## Discussion

In summary, we have demonstrated that Fermi-surface topology can directly determine quantum Hall hierarchy in Bernal tetralayer graphene. We note that the formation of three symmetry-related Dirac gullies and gully-related quantum Hall states have previously been reported in trilayer graphene[40], and the trigonally Fermi surface in bilayer graphene was probed by quantum oscillations[41]. However, previous studies primarily focused on the emergence and symmetry breaking of gully degrees of freedom, whereas here we demonstrate that Lifshitz-reconstructed pockets can generate fully quantized quantum Hall states with exceptional robustness at low magnetic fields. Unlike conventional graphene quantum Hall states, whose degeneracies are determined by internal spin and valley symmetries, the observed $\nu = \pm 6$ states derive their sixfold degeneracy from the combination of spin and emergent pocket degrees of freedom. The pocket degree of freedom is not an intrinsic property of the Bloch wavefunction, but instead emerges from the geometry and crystal symmetry of the reconstructed Fermi surface. Our results demonstrate that Landau quantization can directly inherit the geometry and symmetry of a Lifshitz-reconstructed Fermi surface, leading to a distinct class of Lifshitz-reconstructed quantum Hall states. Reconstruction of momentum-space electronic structure can generate new emergent quantum numbers that control Landau-level degeneracy and stability. Lifshitz transitions therefore provide a new route for engineering robust quantum Hall states through Fermi-surface topology.

The emergence of a pocket degree of freedom raises several interesting questions for future investigation. An important direction will be to explore whether electron-electron interactions can spontaneously break the symmetry between the three pockets, leading to interaction-driven nematic or valley-polarized gully phases. Another intriguing possibility is the realization of fractional quantum Hall states in the reconstructed three-pocket regime, where the interplay between topology, interactions, and emergent pocket symmetry may produce correlated phases beyond those accessible in conventional graphene systems[42,43].

## Data availability

All relevant data are available from the corresponding author on reasonable request.

## Author Contributions

Y.S. conceived the presented idea and directed the project. Z.S. fabricated the devices and performed the electrical measurements. L.H. and W.Q. performed the calculations. L.C., Z.W. and P.T. helped with fabricating the devices. L.C. and Z.W. assisted with the measurements. Y.S., Z.S., L.H., W.Q., L.C., Z.W., P.T. and W.L. contributed to the interpretation of the experimental data. K.W. and T.T. grew the bulk hBN crystals. Y.S., Z.S., L.H. and W.Q. contributed to the writing of the manuscript. All authors discussed and commented on the manuscript.

## Acknowledgments

This work was supported by the National Key Research and Development Program of China (Grant No. 2024YFA1409700), the National Natural Science Foundation of China (Grant No. 12274402, 62125404, U24A20285), Beijing Natural Science Foundation (Grant No. Z220005). Partial theoretical work is supported by the National Natural Science Foundation of China (Grants No. 12488101, No. 12574058, and No. 92265203), the Strategic Priority Research Program of the Chinese Academy of Sciences (Grants No. XDB0460000 and No. XDB28000000), and the Quantum Science and Technology-National Science and Technology Major Project (Grants No. 2024ZD0300104 and No. 2021ZD0302600). K.W. and T.T. acknowledge support from the JSPS KAKENHI (Grant Numbers 21H05233 and 23H02052) and World Premier International Research Center Initiative (WPI), MEXT, Japan.

## Competing Interests

The authors declare no competing interests.

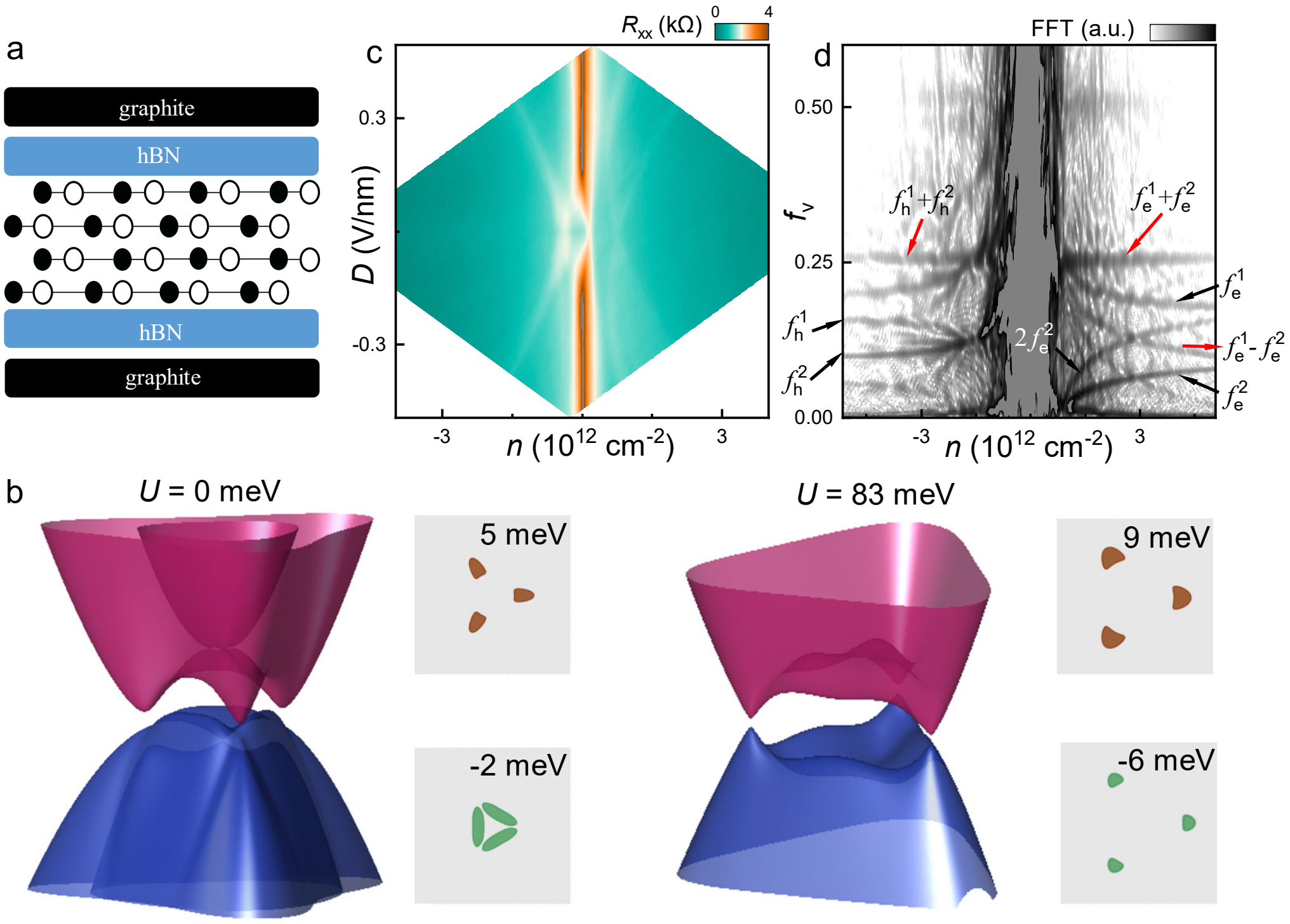

**Fig. 1 | Transport characteristics of B4LG. a**, Schematic of B4LG device structure. **b**, Calculated three-dimensional band structures and typical three-pocket Fermi surfaces of B4LG under displacement fields $U = 0$ (left) and 83 meV (right), respectively. **c**, $R_{xx}(n, D)$ mapping in the absence of magnetic field. **d**. FFT analysis of $R_{xx}(1/B)$ vs $n$ and the normalized frequency $f_v = f_B \times e/nh$, where $f_B$ is the frequency measured in Tesla. The raw data used for FFT analysis are plotted in Supplementary Fig. S2a. The magnetic field range used for FFT analysis is (0.7 T, 3.5 T). The black arrows indicate the fundamental frequencies, and the red arrows denote the sum and subtraction of these fundamental frequencies.

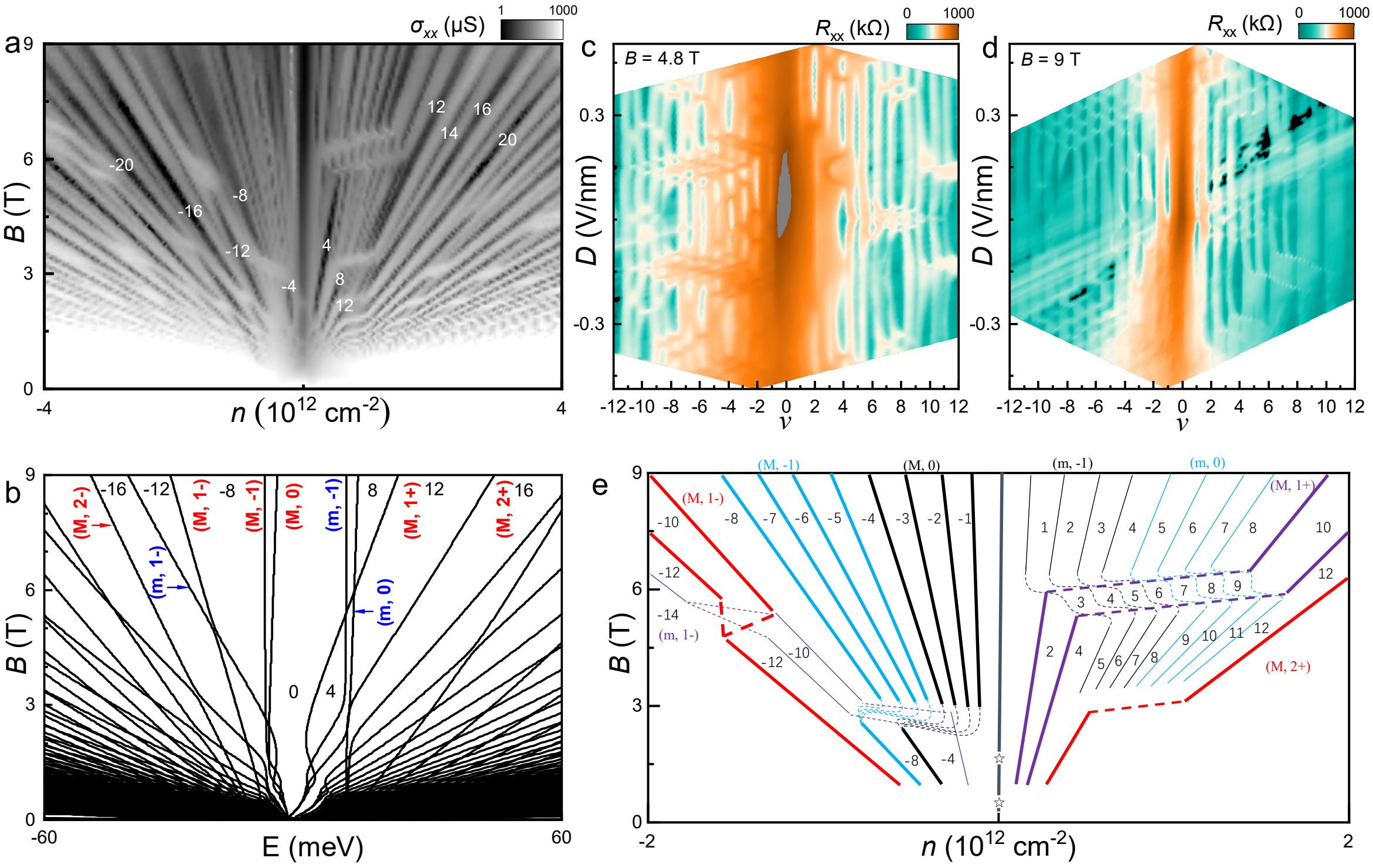

**Fig. 2 | Quantum Hall Effect in B4LG. a**, Landau fan diagram $\sigma_{xx}(n, B)$ at $D = 0$. The numbers denote the corresponding filling factors. **b**, Calculated LL spectra by tight-binding method with interlayer potential $U = 0$. The colored labels indicate the quantum states of each LL. **c-d**, $R_{xx}(\nu, D)$ mappings at $B = 4.8$ T(**c**) and 9 T(**d**), respectively. The states with $\nu = 5$ to 12 in (**c**) are the same symmetry-broken LLs associated with $\nu = 1$ to 8 in (**d**)**.** **e**, Summarized symmetry-broken LL crossings. The thick lines indicate the LLs originating from M-band, and the thin lines denote that from m-band. The dashed lines highlight the LL crossings. The numbers are the corresponding filling factors.

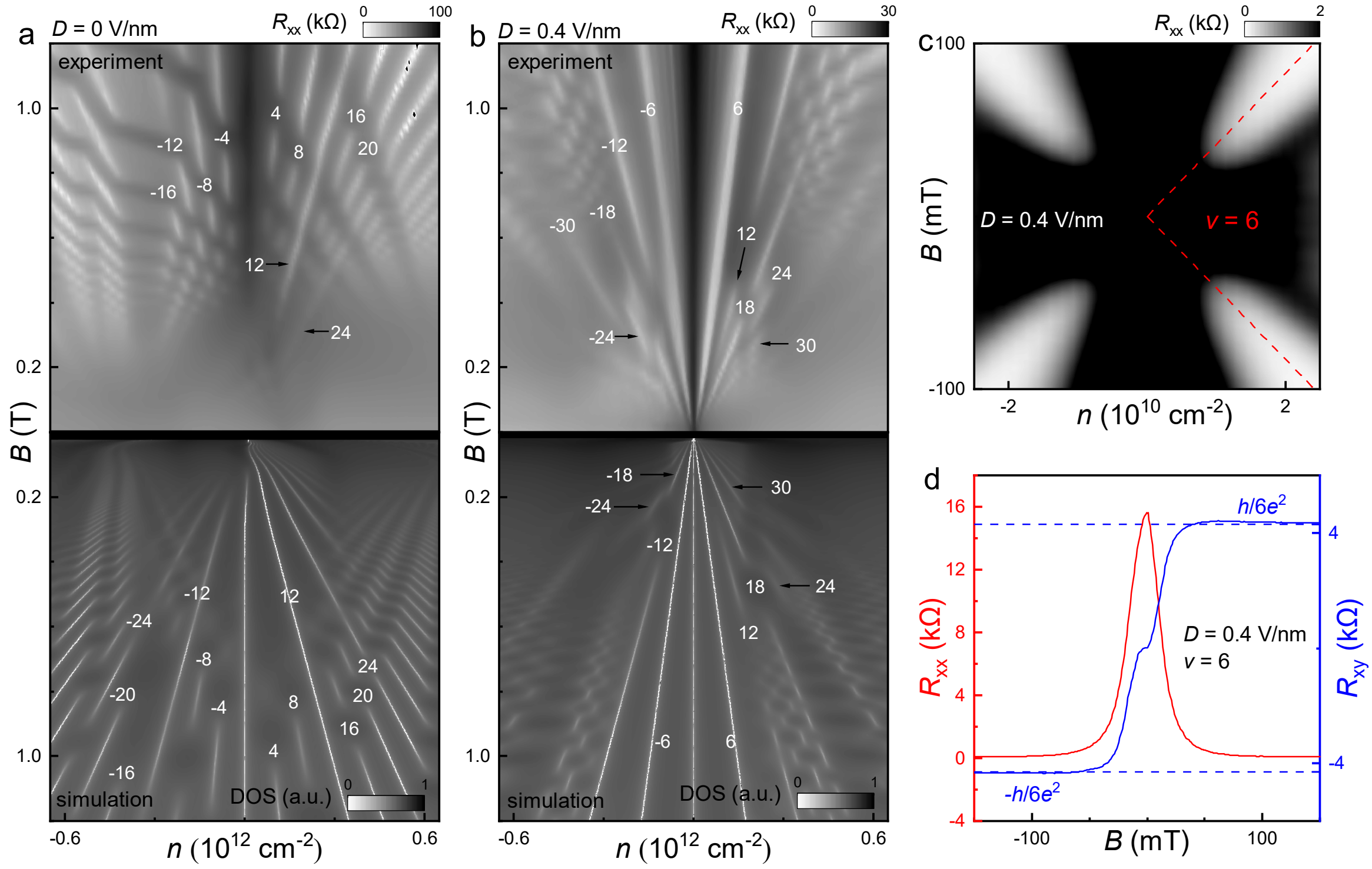

**Fig. 3 | Robust Lifshitz-reconstructed Quantum Hall States**. **a-b**, Landau fan diagram $R_{xx}(n, B)$ at $D = 0$ (**a**) and $D = 0.4$ V/nm(**b**). The upper panels are the experimental data while the lower panels are calculated DOS. The numbers denote the corresponding filling factors. **c**, Color plots of $R_{xx}(n, B)$ at $D = 0.4$ V/nm in the lower field range. The dashed lines indicate the $n$-$B$ relation for the robust QH states $v = 6$. **d**, Line cut of $R_{xx}(B)$ and $R_{xy}(B)$ at $v = 6$ and $D = 0.4$ V/nm. The dashed line indicates quantized resistance $h/6e^2$. $R_{xy}$ is well quantized at $h/6e^2$ when $B \geq 35$ mT.

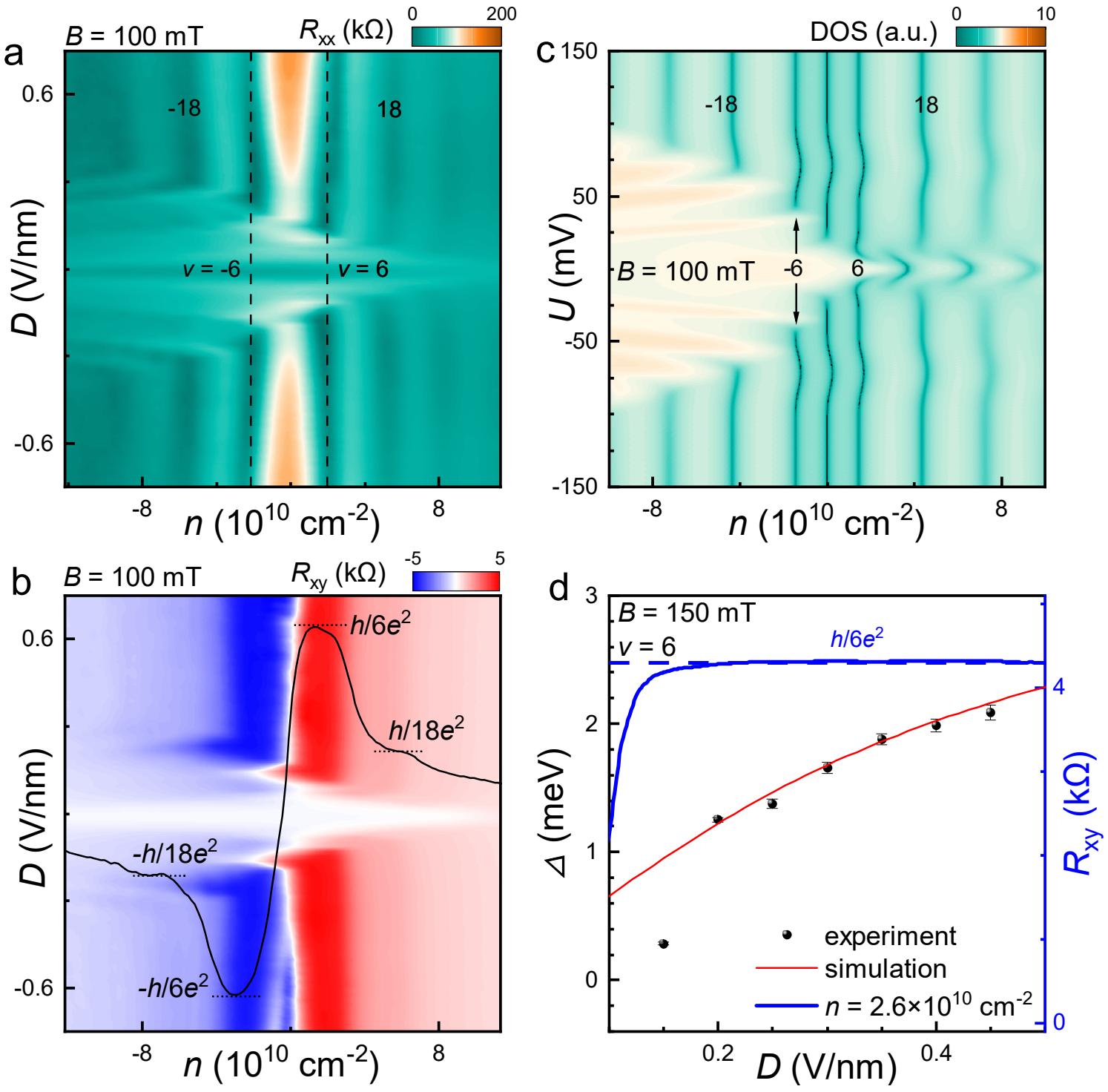

**Fig. 4 | *D* dependence of the QH states**. **a-b**, Color plots of $R_{xx}$ and $R_{xy}$ as a function of $n$ and $D$ at $B$ = 100 mT. The black line in **b** shows the quantized Hall resistance with $\nu = \pm 6$ and $\pm 18$ at $D$ = 0.4 V/nm. **c**, Calculated DOS as a function of $n$ and $U$ under $B$ = 100 mT. **d**, Extracted thermal activation gaps $\Delta$ of the state at $v$ = 6 and $B$ = 150 mT. The red line and black symbols indicate the calculated and experimental results, respectively. The blue line shows $R_{xy}(D)$ at $v$ = 6 and $B$ = 150 mT. $R_{xy}$ is well-quantized at $h/6e^2$ when $D > 0.15$ V/nm.

# Supplementary Materials

## 1. Device fabrication

The tetralayer graphene sheets and hBN flakes (20-50 nm) are obtained by mechanical exfoliation from bulk crystals and deposited on $Si/SiO_2$ substrate. The number of graphene layer is identified by optical contrast and confirmed by Raman spectroscopy, shown in Fig. S1. The B4LG device with dual graphite gates is assembled using the standard dry-transfer technique with poly(bisphenol A carbonate) coated PDMS stamps. The stacking sequence from top to bottom is: top graphite gate, top hBN, B4LG, graphite as the contact electrodes, bottom hBN and bottom graphite gate. The graphite contact electrodes can reduce the impact of gate asymmetry and improve the contact resistance under high magnetic fields. The entire stack is released onto the $Si/SiO_2$ substrate at 190 ℃ at a very slow speed to minimize bubbles at the interfaces. Subsequently, the stack is shaped into Hall bar geometry using electron beam lithography (EBL) and inductively coupled plasma (ICP) etching with $CHF_3/O_2$, and Cr/Pd/Au (5 nm/35 nm/35 nm) is deposited as the metal edge contact by electron beam evaporation.

## 2. Transport measurements

All measurements were taken in a superconducting magnet cryostat at 280 mK, unless otherwise specified. Standard low-frequency lock-in techniques were used to perform the electrical transport measurements. The bias current is limited to 10 nA. DC voltage source meters were used to apply the dual-gate voltages. The dual-gate structure enables us to tune the carrier density ($n = \frac{c_t v_t + c_b v_b}{e}$) and the vertical electric displacement field ($D = \frac{c_t v_t - c_b v_b}{2\varepsilon_0}$), where $V_t$, $V_b$, $\varepsilon_0$, $C_t$ and $C_b$ are the top gate voltage, the bottom gate voltage, the vacuum permittivity, the top gate and bottom gate capacitance per area, respectively.

We use the magnetic-field symmetrization/antisymmetrization procedure to remove the small mixture between the longitudinal and transverse voltage signals arising from unavoidable contact misalignment. We therefore make use of the different magnetic-field parities of the longitudinal and Hall resistances, namely $R_{xx}(+B) = R_{xx}(-B)$ and $R_{xy}(+B) = -R_{xy}(-B)$, and extract

$$R_{xs}^{sym}(B) = \frac{R_{xx}^{raw}(+B) + R_{xx}^{raw}(-B)}{2}$$

and

$$R_{xy}^{asym}(B) = \frac{R_{xy}^{raw}(+B) - R_{xy}^{raw}(-B)}{2}$$

Specifically, the experimental data in Fig. 3, Fig. 4d and Fig. S4a, b are processed using the conventional symmetrization/antisymmetrization procedure to remove the mixture between longitudinal and transverse voltage signals arising from contact misalignment.

## 3. Theoretical calculation

The single-particle electronic band structure and Landau levels of ABAB-stacked tetralayer graphene were calculated using a tight-binding model. An $8 \times 8$ Hamiltonian (accounting for 4 layers and 2 sublattices per layer) was diagonalized to obtain the dispersion relations. The effect of a perpendicular magnetic field $B$ was incorporated via the Peierls substitution, $\boldsymbol{k} \rightarrow \boldsymbol{k} + e\boldsymbol{A}/\hbar$, to compute the Landau levels.

The density of states (DOS) was calculated by Gaussian broadening of each Landau level with a width of 0.25 meV. The charge neutrality point was determined from the DOS at each parameter set, and the carrier density was obtained by integrating the DOS relative to the charge neutrality point.

The hopping parameters employed in this study are as follows: the intralayer hopping energy $\gamma_0 = 3$ eV; interlayer hopping parameters $\gamma_1 = 0.39$ eV, $\gamma_3 = 0.3$ eV, $\gamma_4 = 0.04$ eV, $\gamma_2 = -0.02$ eV, and $\gamma_5 = 0.04$ eV; and the energy difference between sublattice sites $\delta_{AB} = 40.8$ meV. Here, the notation $\gamma_i$ denotes surface-related interlayer couplings, while $\Gamma_j$ represents bulk interlayer hopping terms, with values $\Gamma_1 = 0.32$ eV, $\Gamma_3 = 0.25$ eV, and $\Gamma_4 = 0.032$ eV. The hopping parameters employed in this study are adopted from Ref.[1], where they were experimentally constrained by matching the Landau-level (LL) crossings calculated within a k·p continuum model to those observed in magnetotransport measurements.

We calculated constant-energy contours at several representative Fermi energies, shown in Supplemental Fig. S5, to show systematically how the Fermi-surface topology evolves as the chemical potential is varied. The iso-energy contours $E(k_x, k_y)$ at $U = 0$ and $U = 83$ meV explicitly reveal the trigonal warping of the low-energy bands induced by the $\gamma_3$ hopping. The constant-energy contours develop three disconnected electron pockets at low energies, providing a direct momentum-space visualization of the multiple Fermi pockets relevant to the Lifshitz-reconstructed quantum Hall states.

## 4. Mean-field analysis of interaction-driven topological phases

To explore possible interaction-driven topological phases, we generalized the sublattice symmetry breaking developed for bilayer graphene to the case of B4LG[2,3], and compute the corresponding band structure and Chern numbers, as shown in Fig. S6. In even-layer graphene, sublattice symmetry can be spontaneously broken in the presence of electronic interactions, leading to an interaction-induced band gap. To simplify the analysis of topology and interaction effects, the low-energy band structure and Chern number were computed within a reduced basis consisting of the four sites $(\mathrm{A}_1, \mathrm{B}_4, \mathrm{B}_2, \mathrm{A}_3)$. In this representation, the tetralayer system can be viewed as two pseudospin doublets: ($\mathrm{A}_1$, $\mathrm{B}_4$) and ($\mathrm{B}_2$, $\mathrm{A}_3$), corresponding to light- and heavy-mass sub-bands, respectively. Within a mean-field treatment, the quasiparticle ordered-state Hamiltonian of B4LG is written as:

$$H_{B4LG} = H_0 + H_U + \tau\lambda\sigma_z \otimes \sigma_z,$$

where: $H_0$ is the single-particle low-energy Hamiltonian, $H_U$ describes the interlayer potential induced by the displacement field, the last term represents the interaction-induced gap, $\tau = \pm 1$ labels the valley index, and $\sigma_i$ are Pauli matrices acting on which-layer degree of freedom. The single-particle Hamiltonian $H_0$ can be expressed as:

$$
\begin{gathered}
H_0 = \frac{2p^2 v_0 v_4}{\gamma_1}(\sigma_0 \otimes \sigma_0) + \left[\frac{\gamma_2}{2} + \frac{p^2 v_0(\gamma_1 \widetilde{v_4} - \Gamma_1 v_4)}{\gamma_1^2}\right](\sigma_x \otimes \sigma_x) \\
+ \frac{\Gamma_1 v_0^2}{\gamma_1^2}\left[\frac{1}{2}(\sigma_0 + \sigma_z) \otimes \left((k_x^2 - k_y^2)\sigma_x + 2k_x k_y \sigma_y\right)\right] \\
+ \frac{v_4(\Gamma_1 v_4 - 2\gamma_1 \widetilde{v_4})}{\gamma_1^2}\left[\frac{1}{2}(\sigma_0 - \sigma_z) \otimes \left((k_x^2 - k_y^2)\sigma_x - 2k_x k_y \sigma_y\right)\right] \\
+ \widetilde{v_3}\left[\frac{1}{2}(\sigma_0 - \sigma_z) \otimes \left(k_x \sigma_x + k_y \sigma_y\right)\right] \\
+ v_3\left[k_x(\sigma_x \otimes \sigma_0) - k_y(\sigma_y \otimes \sigma_z)\right]
\end{gathered}
$$

$$-\frac{v_0^2+v_4^2}{\gamma_1}\left[k_x(\sigma_x \otimes \sigma_0) - k_y(\sigma_y \otimes \sigma_z)\right],$$

Here, the parameters $v_i = \sqrt{3}a_0\gamma_i/2$ ($\widetilde{v}_i = \sqrt{3}a_0\Gamma_i/2$) and $\pi = \tau k_x + ik_y$ are obtained by expanding the tight-binding Hamiltonian around small momenta around the valley points. The angle $\phi_p$ is defined as $\tan \phi_p = k_y/k_x$, while $p^2 = k_x^2 + k_y^2$. The reason for using this basis is that the four layers could be seen as two pseudospin doublets, $(A1, B4)$ and $(B2, A3)$, respectively. The Berry curvature of the nth band is calculated as:

$$B_n(k) = -\mathrm{Im} \sum_{m \neq n} \frac{<n|\nabla H|m><m|\nabla H|n>}{(E_m - E_n)^2}.$$

Chern numbers are obtained by integrating the Berry curvature over the Brillouin zone. This procedure allows us to determine the valley-resolved and total Chern numbers associated with the interaction-induced topological phases.

The low-energy bands are described in the basis wavefunctions localized on sites $(\mathrm{A}_1, \mathrm{B}_4, \mathrm{B}_2, \mathrm{A}_3)$. $(\mathrm{A}_1, \mathrm{B}_4)$ and $(\mathrm{B}_2, \mathrm{A}_3)$ define the pseudospin sublattices corresponding to the light- and heavy-mass subbands, respectively. As illustrated in Fig. S6a, in the absence of interactions, electrons in K and K' valleys are symmetrically distributed among the layers. Electronic interactions spontaneously lift the twofold pseudospin degeneracy, driving layer polarization of different spin–valley flavors. The broken symmetry is characterized by the sign of the order parameter $\lambda$. As we focus on the regime with finite displacement field—where inversion symmetry are explicitly broken—we assign opposite signs of $\lambda$ to opposite valleys. In this configuration, carriers from the same valley preferentially occupy the same layer. This mechanism can be interpreted as an effective valley-dependent on-site sublattice potential. For example, the on-site energy of $\mathrm{A}_1$ shifts by $+\lambda$ for K-valley carriers and $-\lambda$ for K′-valley carriers. The resulting ordered state corresponds to an alternating-layer valley-polarized configuration that produces an anomalous Hall effect, finite orbital magnetization, and a nonzero Chern number, as schematically shown in Fig. S6b.

Figs. S6c–d present the calculated Berry curvature distributions of the first and second valence bands in valleys K and K′. Owing to trigonal warping at low energies, the Berry curvature exhibits threefold rotational symmetry. Importantly, in the presence of the interaction-induced gap term, the Berry curvature in opposite valleys remains opposite in sign but differs in magnitude. In contrast, without the gap term, opposite valleys possess Berry curvature of equal magnitude and opposite sign, yielding zero total Chern number. The Chern number is obtained by integrating the Berry curvature over the Brillouin zone. Figs. S6e–f show the evolution of the band structure and valley-resolved Chern numbers as a function of interlayer potential $U$ for $\lambda = 5$ meV. In valley K (Fig. S6e), the gap between the first conduction and valence bands closes at $U \approx 3$ meV and subsequently reopens, signaling a topological phase transition. Correspondingly, the Chern number of valley K changes from 0 to 3. In contrast, the Chern number of valley K′ remains zero. Including the twofold spin degeneracy, the total Chern number of B4LG therefore changes from 0 to 6 as $U$ increases, demonstrating that an interaction-driven $C = 6$ phase is, in principle, supported by the B4LG electronic structure.

To further elucidate the topological phase diagram, we calculate the total Chern number as a function of interlayer potential $U$ and order parameter magnitude $\lambda$ (Fig. S6g). The $C = 6$ topological phase emerges for interaction-induced gap values as small as $\lambda \approx 1$ meV, indicating that such an interaction-driven topological phase can be stabilized within a relatively weak-coupling regime of the model. A related $C = 2$ Chern insulating state driven by orbital magnetism and stabilized by a small magnetic field of approximately 20 mT was reported in ultrahigh-quality suspended bilayer graphene[4]. Although the experimentally observed quantum Hall states are well described within the single-particle framework presented in the main text, these calculations illustrate that interaction-driven topological phases may also become accessible under finite displacement field in B4LG and motivate future experimental investigation.

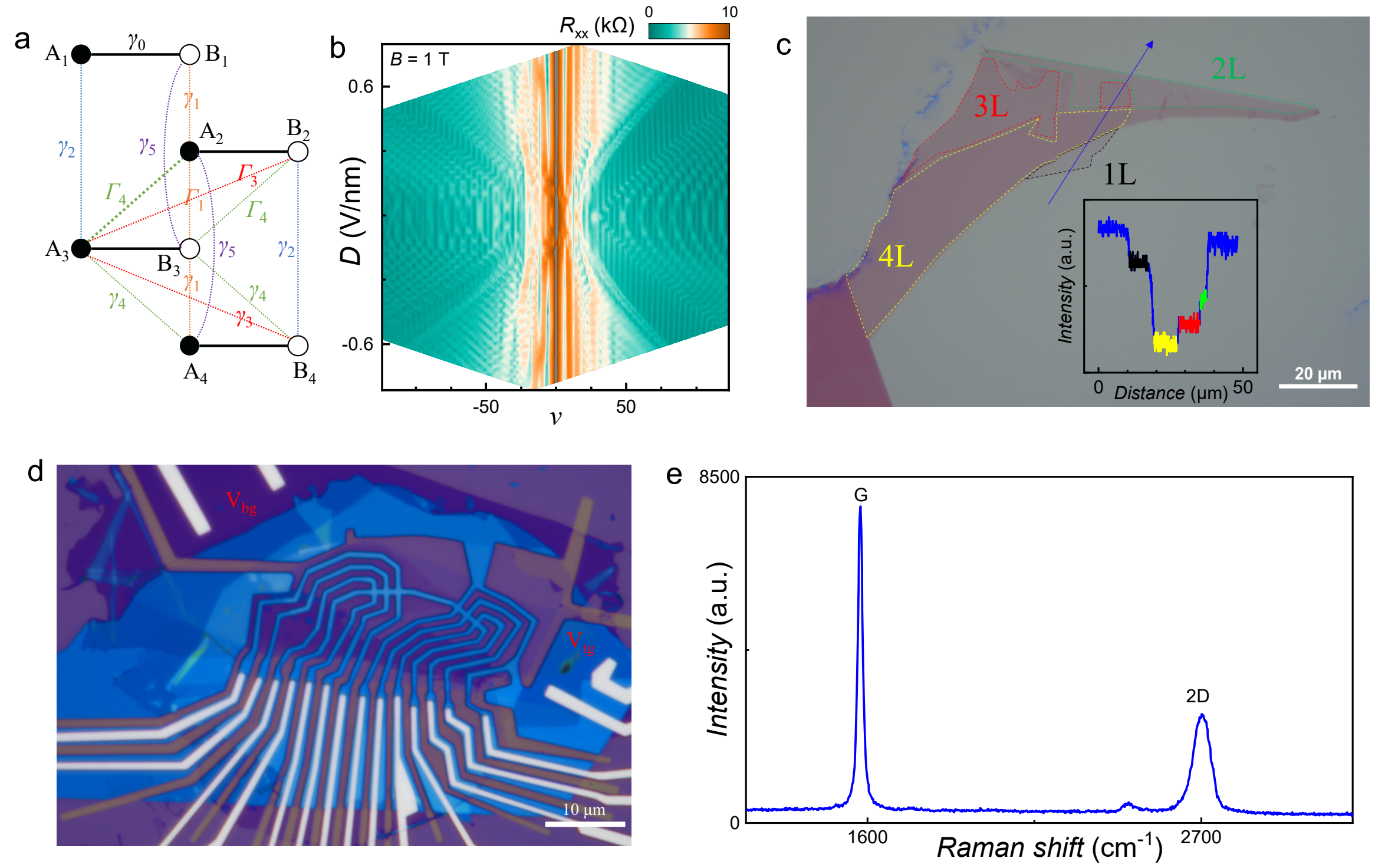

**Fig. S1 | Characteristics of B4LG. a**, Crystal structure of B4LG. Solid and empty circles indicate the two sublattices, respectively. $\gamma$'s and $\Gamma$'s denote the hopping parameters used for tight-binding calculations. **b**, Color plot of $R_{xx}$ vs filling factor $\nu$ and displacement field $D$ at $B = 1$ T. Two sets of LLs lead to a complicated crossing pattern. **c**, Optical image of graphene flake. The inset shows clearly distinguishable optical contrasts for different layer numbers. The blue arrow indicates the direction of identification. **d**, Optical image of one Hall bar device. **e**, Raman spectroscopy of Bernal-stacked tetralayer graphene.

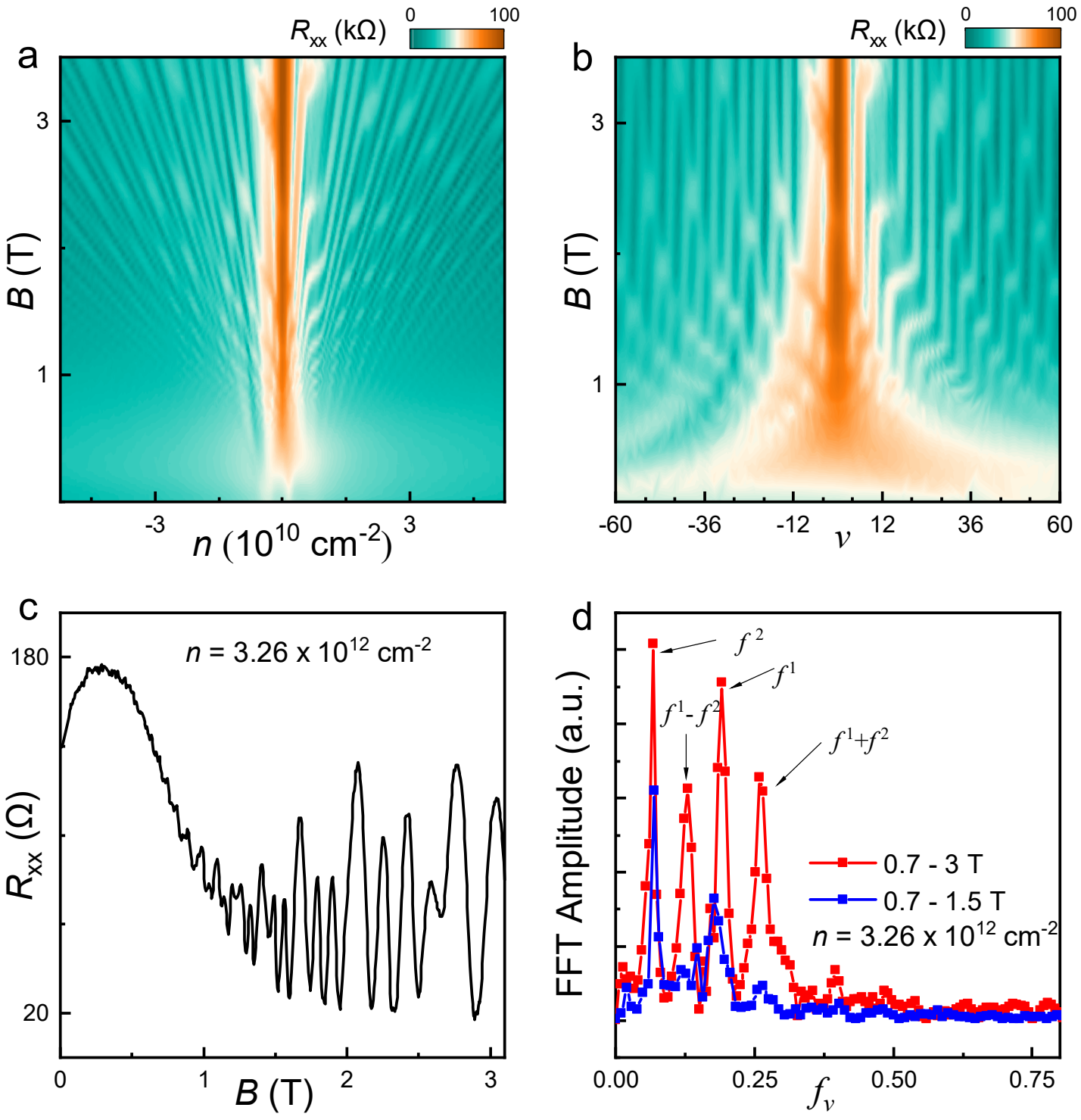

**Fig. S2 | Quantum oscillation and fermiology of B4LG. a**, Color plot of $R_{xx}(n, B)$ when $D = 0$ for $B < 3.5$ T when only single-particle QH states are resolved. **b**, Same data as in (**a**), but the horizontal axis is converted to filling factor $\nu = nh/Be$, where $h$ is the Planck’s constant, $e$ is the elementary electron charge. **c**, Line cut $R_{xx}$ $(B)$ at $n = 3.26 \times 10^{12}$ $cm^{-2}$. **d**, FFT analysis computed using the raw data in (**c**). The red and blue lines are the results computed using the magnetic field ranges (0.7 T, 3 T) and (0.7 T, 1.5 T), respectively. Additional frequencies at the sum and difference of the fundamental frequencies appear at larger $B$.

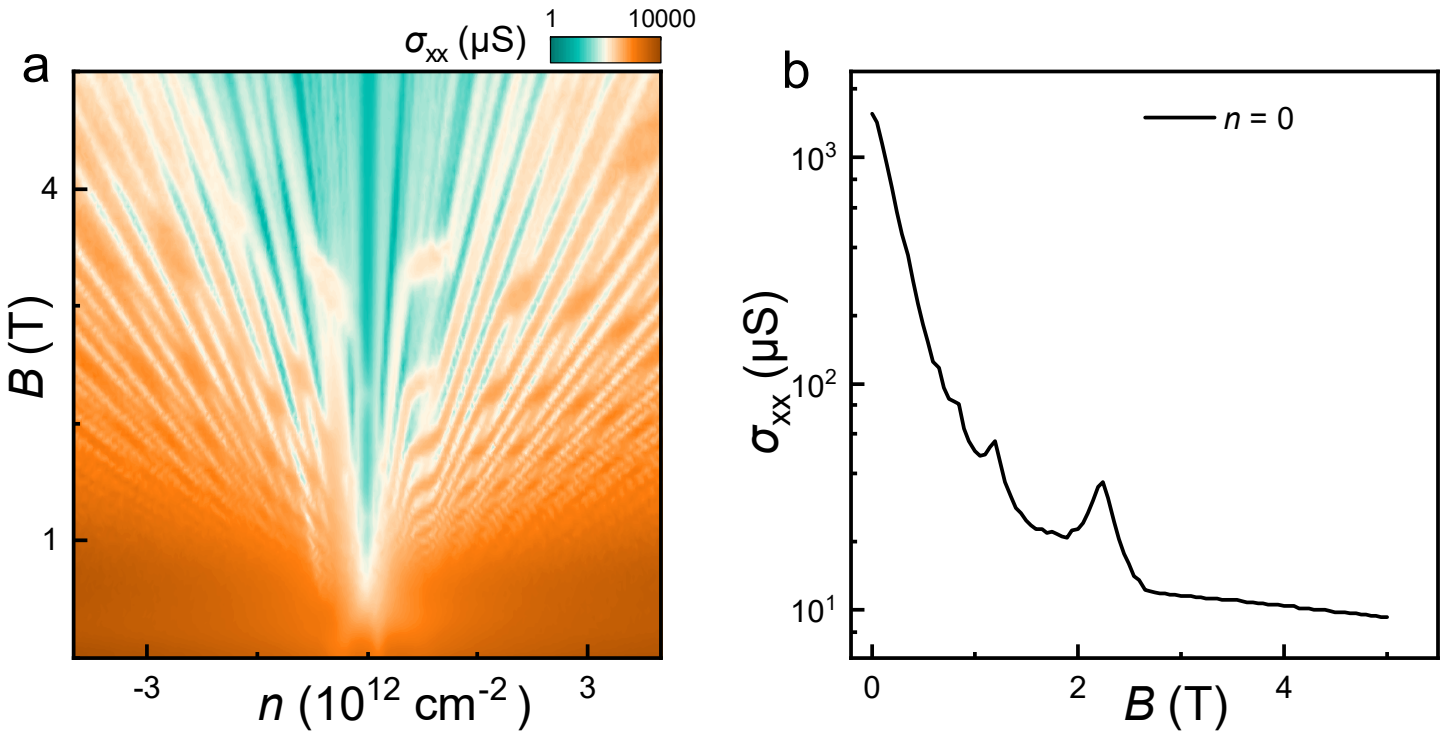

**Fig. S3 | Landau level crossings at CNP in B4LG. a**, Color plot of $\sigma_{xx}(n, B)$ at $D = 0$. **b**, Line cut of $\sigma_{xx}(B)$ at CNP, showing the quantum oscillation in $B$ due to LL crossings.

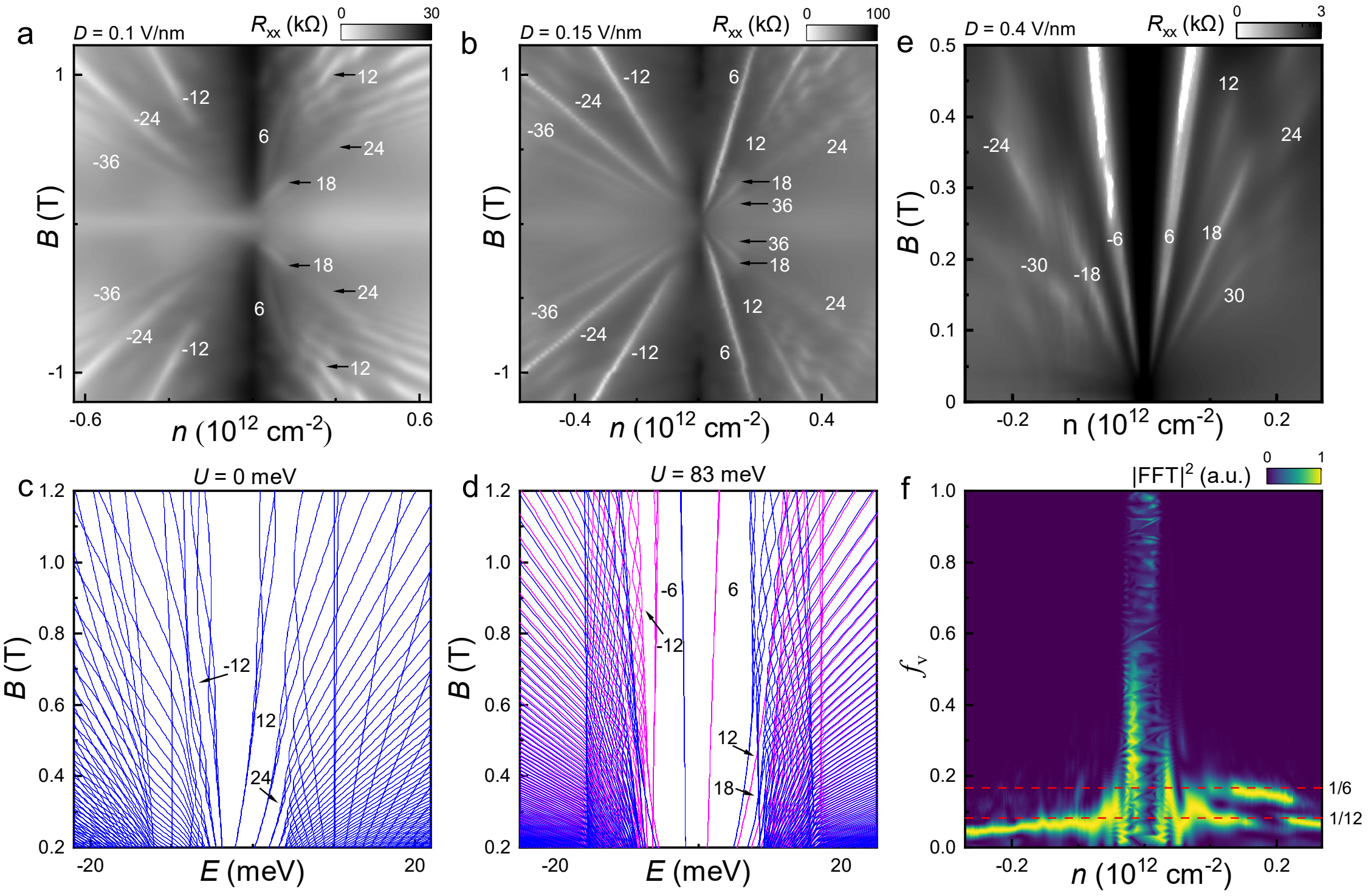

**Fig. S4 | QH states under finite *D*.** Color plot of $R_{xx}(n, B)$ at $D = 0.1$ V/nm (**a**), $D = 0.15$ V/nm (**b**) and $D = 0.4$ V/nm (**e**). The numbers indicate the corresponding filling factors. Calculated Landau-level spectra at $U = 0$ (**c**) and $U = 83$ meV (**d**). The Landau levels associated with the K and K′ valleys are shown in magenta and blue, respectively. **f**, FFT amplitude vs $n$ and the normalized frequency $f_v$ for $D = 0.4$ V/nm. The raw data used for FFT analysis are shown in (**e**) and the magnetic field range used for FFT analysis is [0.1 T, 0.5 T].

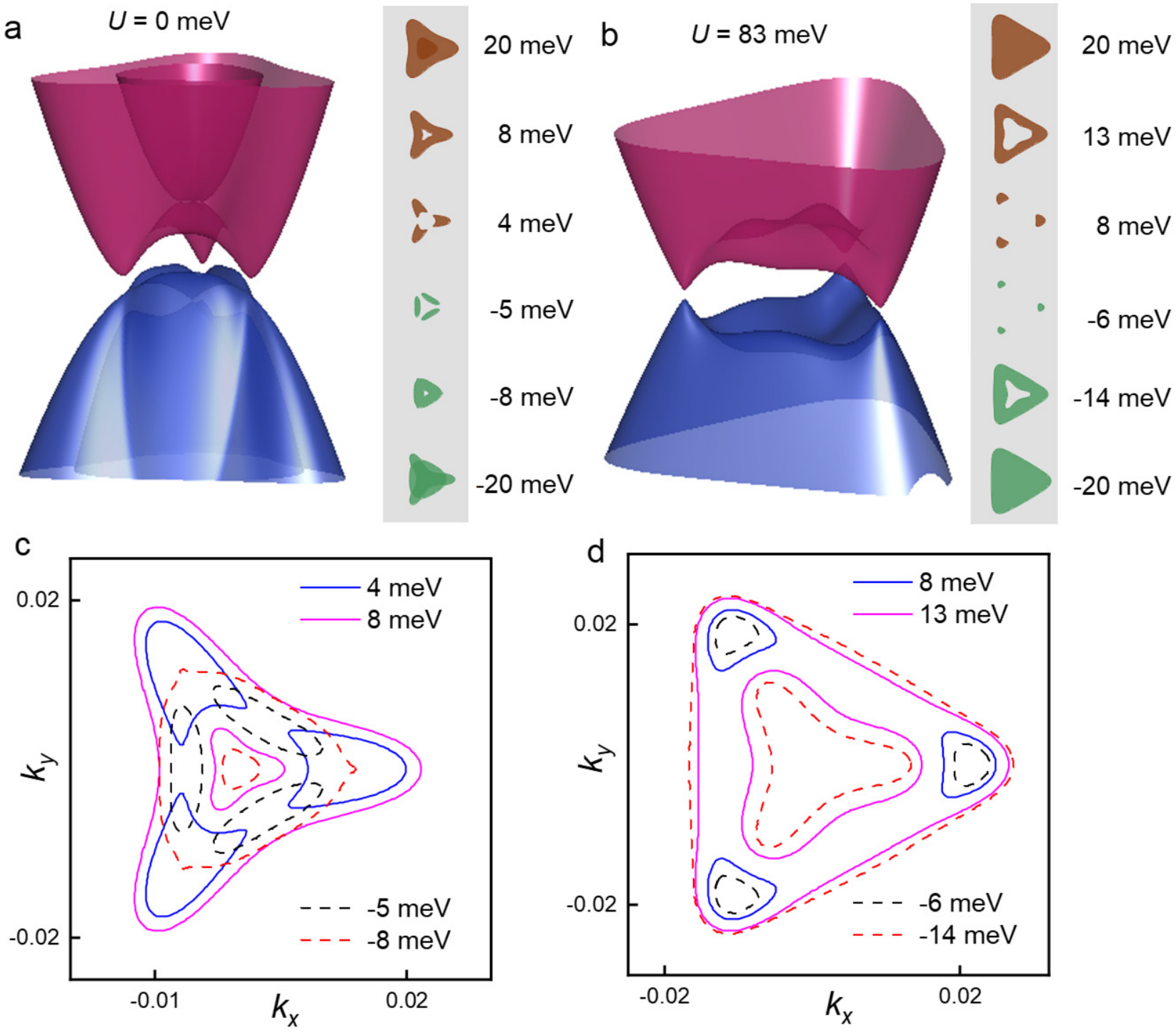

**Fig. S5 | Evolution of the Fermi surface at $U = 0$ and $U = 83$ meV. a-b**, Three-dimensional band structures and trigonally warped Fermi surfaces at $U = 0$ (**a**) and $U = 83$ meV (**b**). **c-d**, Constant-energy contours $E(k_x, k_y)$ at several representative Fermi energies for $U = 0$ (**c**) and $U = 83$ meV (**d**).

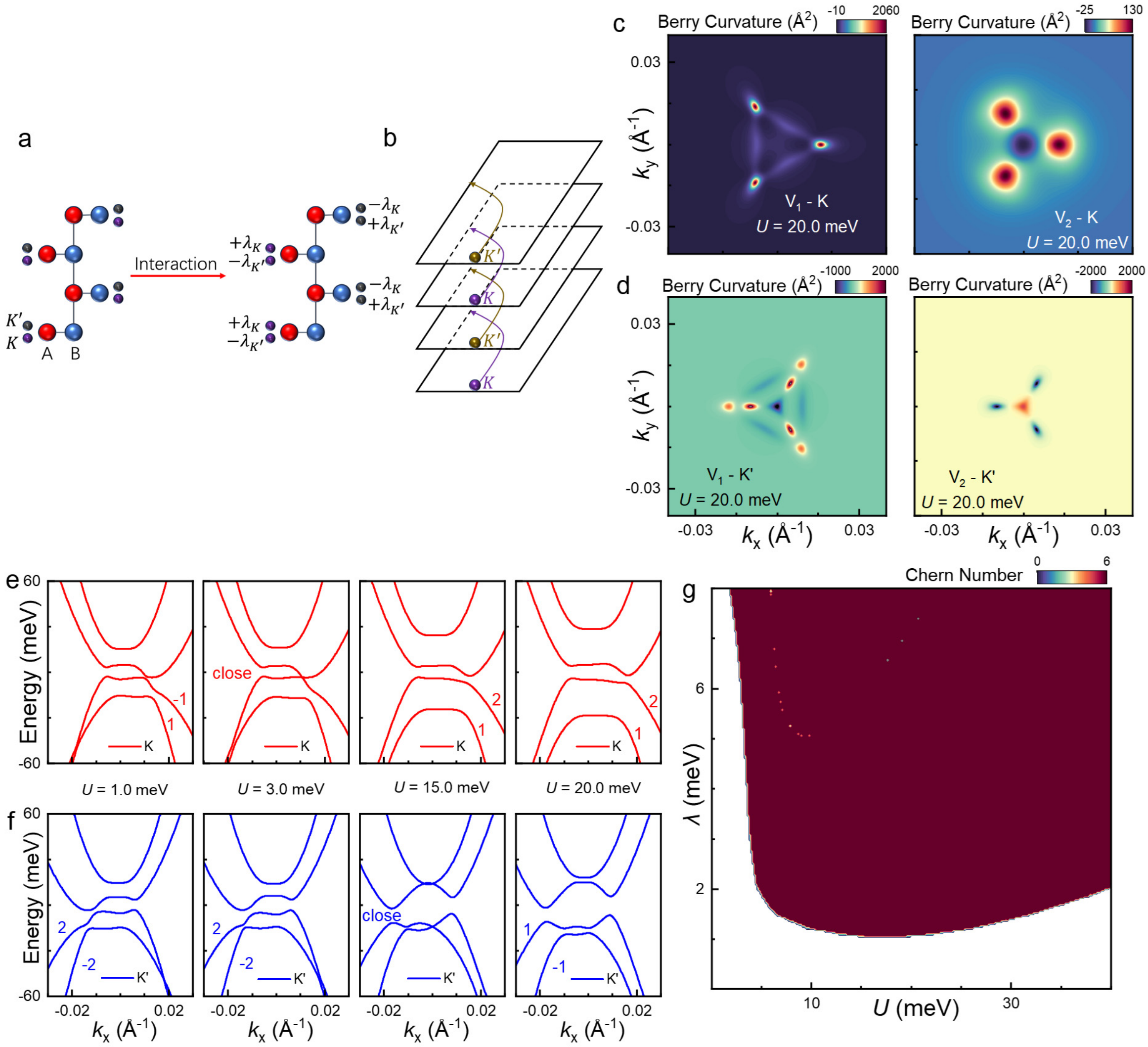

**Fig. S6 | Calculation of the band structure and possible topological state in B4LG.** **a-b**, Lattice structure and schematic of quantum anomalous Hall effect. **c-d**, Calculated Berry curvature distribution of the first and second valence bands in valleys K and K′. **e-f**, Evolution of the band structure and valley-resolved Chern numbers of B4LG with increasing interlayer potential $U$. **g**, Calculated Chern number as a function of interlayer potential $U$ and interaction-induced order parameter term $\lambda$.